\documentclass[usenatbib]{mnras}
\usepackage{graphicx}
\usepackage{amsmath,amssymb}
\usepackage{subcaption}
\usepackage{xcolor}
\usepackage{bm}

\title[Likelihood Ratio Tests with Parameter Boundaries]
{Likelihood Ratio Tests with Correlated Parameters near Boundaries: Implications for CMB $B$-mode Searches}

\author[G. Kiddier and S. Gratton]{
Georgia Kiddier$^{1}$
and Steven Gratton$^{1,2}$
\\
$^{1}$Centre for Theoretical Cosmology, Department of Applied Mathematics and Theoretical Physics,\\
University of Cambridge, Wilberforce Road, Cambridge, CB3 0WA, UK\\
$^{2}$Kavli Institute for Cosmology Cambridge, Madingley Road, Cambridge, CB3 0HA, UK
}

\date{11 December 2026}
\begin{document}

\maketitle
\begin{abstract}
In inference problems, physically acceptable parameter values are often bounded. For example, the tensor-to-scalar ratio $r$, constrained by the $B$-mode polarisation of the cosmic microwave background (CMB), must be nonnegative. CMB $B$-mode pipelines are commonly validated on simulations with $r=0$, by comparing the fraction of simulations whose marginal posterior for $r$ peaks at zero with the Chernoff value of one half. However, $r$ is inferred jointly with foreground amplitudes that are also nonnegative. When both $r$ and a foreground amplitude are zero in the null model, this fraction depends on the correlation between them. In a Gaussian model with flat amplitude priors, we derive an exact one-dimensional integral for the fraction, and obtain the rest of the null distribution of the ratio of the marginal posterior at zero to its maximum from a single numerical grid computation, which does not incur sampling noise. Negative correlation between $r$ and the bounded nuisance parameter raises the fraction above one half, more strongly than for the profile likelihood. In simulations of a bandpower model motivated by CMB analyses, the measured fraction agrees with the Gaussian-model prediction. At the mean bandpowers for the published null simulation inputs, the public BICEP/Keck likelihoods show anticorrelations of the required sign, between $r$ and the synchrotron amplitude in BICEP/Keck 2018, and between $r$ and the departure from perfect dust correlation in BICEP/Keck 2015. An excess or deficit of simulations peaking at zero can therefore arise from marginalising over correlated bounded foreground parameters.
\end{abstract}
\section{Introduction and scope}

Primordial gravitational waves would generate a large-scale CMB $B$-mode signal whose amplitude is parametrised by the tensor-to-scalar ratio $r$ \citep{kamionkowskiProbePrimordialGravity1997,seljakSignatureGravityWaves1997a}. The signal is faint relative to lensing and Galactic foregrounds, so constraints on $r$ are obtained jointly with foreground amplitudes and other nuisance parameters. The BICEP/\textit{Keck} 2018 analysis, which motivates the application considered here, reported $r_{0.05}<0.036$ at 95 per cent confidence \citep{collaborationBICEPKeckXIII2021a}. Future experiments target uncertainties of order $\sigma_r\sim10^{-3}$ \citep{collaborationSimonsObservatoryScience2019,moncelsiReceiverDevelopmentBICEP2020}, increasing the importance of correctly calibrating validation statistics derived from the likelihood.

A common validation test uses repeated simulations with $r=0$ and compares
the distribution of
\begin{equation}
\lambda=-2\ln\left(\frac{\mathcal{L}_0}{\mathcal{L}_{\rm peak}}\right)
\label{eq:lambda}
\end{equation}
with an analytic null reference. Here $\mathcal{L}_0$ is the value at $r=0$ and
$\mathcal{L}_{\rm peak}$ the maximum over $r\ge0$, using the same
treatment of nuisance parameters in numerator and denominator: fixing,
profiling, or marginalising. These give
different statistics, and the distinction is central to what follows. For a single nonnegative parameter, the usual reference is the Chernoff mixture \citep{chernoffDistributionLikelihoodRatio1954}. In realistic $B$-mode likelihoods, however, $r$ is correlated with foreground amplitudes that are themselves nonnegative. The relevant local parameter space then has two physical boundaries, and the null law depends on their correlation \citep{selfAsymptoticPropertiesMaximum1987,kopylevAsymptoticDistributionLikelihood2011,salucciNoteAsymptoticDistribution2025,salucciAsymptoticDistributionLikelihood2026}.

Cosmological analyses have dealt with the $r$ boundary in several ways. Some extend $r$ to negative values as a diagnostic \citep{tristramPlanckConstraintsTensortoscalar2021,wolzSimonsObservatoryPipeline2024}, while others use profile likelihoods to obtain frequentist constraints independent of priors \citep{campetiNewConstraintTensortoscalar2022a, heroldProfileLikelihoodsCosmology2025a}. These approaches are useful complements, but they do not remove the need to calibrate the marginal posterior ratios already used in MCMC validation pipelines. A profile likelihood handles nuisance parameters by maximisation, whereas a marginal posterior uses integration and therefore depends on the prior measure. The two quantities need not have the same null distribution when a nuisance parameter boundary is active. A nuisance boundary is relevant when the true nuisance value lies at, or within the uncertainty of, that boundary. Recent work by \citet{reiersrudLikelihoodBasedConfidenceCurves2026} derives joint likelihood ratio distributions for two bounded parameters throughout the regime close to the boundaries, with applications to confidence regions. Here we instead study the marginal posterior ratio for one parameter of interest after integrating over a correlated bounded nuisance parameter.

Section~\ref{sec:wilkstheory} sets out the boundary problem and the effective
correlation $\rho_{\rm eff}$ that controls the null distribution once
interior nuisance parameters are reduced over. Section~\ref{sec:toy} treats the
Gaussian model with two parameters. For the marginal statistic that
MCMC pipelines report, the fraction of null realisations
peaking at the boundary reduces to an exact one-dimensional integral,
while the rest of the distribution, for which no closed form is
available, is computed on a grid. The same grid reproduces
the known profile reference for two boundaries with nonnegative correlation. Section~\ref{sec:cmb_likelihoods} applies the model to a
bandpower likelihood motivated by CMB analyses, where the Gaussian-model prediction can be
tested on repeated simulations, and to the public BK18 and BK15
likelihoods, where we measure whether the relevant null correlation
structure is present. The result is a
reference for null validations in which $r$ is correlated with a bounded
foreground amplitude, valid to the extent that the likelihood is locally
Gaussian at the null.

\section{Likelihood ratio tests with parameter boundaries}
\label{sec:wilkstheory}

\subsection{From Wilks to parameters at boundaries}
\label{subsec:chernoff}

For regular nested models, Wilks' theorem states that in the
limit of large data volume the profile likelihood ratio statistic follows a chi-squared
distribution,
\begin{equation}
\lambda \sim \chi^2_k,
\end{equation}
where $k$ is the number of additional free parameters in the
full model~\citep{wilksLargeSampleDistributionLikelihood1938}. The result is asymptotic, and holds
only when the true parameters lie in the interior of the
allowed parameter space. When a single parameter of interest is constrained to be nonnegative and its null value is zero, \citet{chernoffDistributionLikelihoodRatio1954} obtained
\begin{equation}
\lambda\sim\tfrac12\chi_0^2+\tfrac12\chi_1^2,
\label{eq:chernoff}
\end{equation}
where $\chi^2_0$ denotes a point mass at zero, that is, a discrete
probability of landing exactly at $\lambda=0$. Half of the null realisations
have an unconstrained estimator below the physical boundary, which then get mapped
to the boundary to give $\lambda=0$.

If a nuisance parameter is also on a boundary, the Chernoff result need
not apply. The null model might be such that both the parameter of interest and a nuisance parameter may sit at zero. The allowed region near the null is
then a quadrant (or a wedge) rather than a half-plane, and the fraction of one-dimensional distributions that peak at zero depends in particular on whether the two parameters are correlated, and with what
sign.

\citet{selfAsymptoticPropertiesMaximum1987} treated such profiled distributions in
generality, showing that the limiting law is fixed by the cone of
allowed directions at the null.
\citet{kopylevAsymptoticDistributionLikelihood2011} gave explicit
weights for one bounded parameter of interest and one bounded
nuisance, and \citet{salucciNoteAsymptoticDistribution2025}
proposed a heuristic extension to negative
correlation. \citet{salucciAsymptoticDistributionLikelihood2026}
characterised the limiting distribution of the profile statistic for
arbitrary numbers of bounded parameters of interest and bounded
nuisances, with an approximation to the mixture weights when several
nuisances are bounded.

These authors' results describe the profile likelihood ratio,
\begin{equation}
\lambda_{\rm prof}=-2\ln\left[
\frac{\mathcal{L}(r=0,\hat\eta_0)}
{\mathcal{L}(\hat r,\hat\eta)}
\right],
\label{eq:lambdaprof}
\end{equation}
in which the nuisance parameters $\eta$ are set by maximisation
twice over, once with the parameter of interest $r$ held at zero, and once with everything maximised. We instead focus here on properties of marginalised distributions.

\subsection{Effective Fisher correlation}
\label{sec:saluccirho}

The null distribution with two active boundaries is controlled by the correlation
between the two parameters at the null. What matters
is not the curvature of the likelihood in the two-dimensional plane
with all other parameters held fixed, but the covariance in that plane when allowing all the other nuisance parameters to vary. In a local Gaussian description, this is the covariance of the
marginal boundary block before imposing its physical truncations.

Let $\boldsymbol\psi$ denote the two bounded parameters
and $\boldsymbol\eta$ the remaining nuisances, taken to lie in the
interior of their allowed ranges. The effective Fisher matrix at the null for the boundary block is given by the Schur complement
\begin{equation}
\mathcal{I}^{\rm eff}_{\psi\psi}
=\mathcal{I}_{\psi\psi}
-\mathcal{I}_{\psi\eta}\left(\mathcal{I}_{\eta\eta}\right)^{-1}\mathcal{I}_{\eta\psi}.
\label{eq:schur}
\end{equation}
The effective correlation coefficient  $\rho_{\rm eff}$ between the two bounded parameters is that of
$(\mathcal{I}^{\rm eff}_{\psi\psi})^{-1}$. The inverse of this Schur
complement is the $\boldsymbol\psi$ block of the full inverse Fisher
matrix,
$(\mathcal{I}^{\rm eff}_{\psi\psi})^{-1}=[\mathcal{I}^{-1}]_{\psi\psi}$.

When no interior nuisances remain,
$\rho_{\rm eff}$ is simply the correlation of the Gaussian with two parameters.

For $\rho_{\rm eff}>0$ the profile statistic follows a mixture of
$\chi^2$ distributions of different degrees of freedom, a form
sometimes written $\bar\chi^2$. This is the case with two bounded parameters
considered in Case~8 of \citet{selfAsymptoticPropertiesMaximum1987}.
The corrected mixture weights are
\begin{equation}
\{\tilde w_0,\tilde w_1,\tilde w_2\}
=
\left\{
\frac12-\frac{\arcsin\rho_{\rm eff}}{2\pi},
\frac12,
\frac{\arcsin\rho_{\rm eff}}{2\pi}
\right\}
\label{eq:saluccigeneral}
\end{equation}
on $\chi_0^2$, $\chi_1^2$ and $\chi_2^2$
\citep{selfAsymptoticPropertiesMaximum1987,kopylevAsymptoticDistributionLikelihood2011,salucciNoteAsymptoticDistribution2025}, where $\chi^2_0$ is again the
point mass at zero of Eq.~\eqref{eq:chernoff}. Equation~\eqref{eq:saluccigeneral} gives the full distribution for
$\rho_{\rm eff}\geq 0$. For $\rho_{\rm eff}<0$, it gives a negative
weight for $\chi_2^2$, which makes the density negative at large
values of the statistic. This motivates the heuristic
extension discussed by \citet{salucciNoteAsymptoticDistribution2025}. For either sign of the correlation, the
probability that the best fit is at $r=0$ is
\begin{equation}
P_0^{\rm prof}=\frac12-\frac{\arcsin\rho_{\rm eff}}{2\pi}.
\label{eq:profile_atom}
\end{equation}
The marginal statistic introduced in the following instead integrates over nuisance parameters and
has a different null distribution, derived in Sec.~\ref{sec:toy}.

\section{A Gaussian model with two boundaries}
\label{sec:toy}

Having discussed frequentist aspects of analyses with boundaries, in this section we go on to discuss a Gaussian model for our Bayesian investigation.

We consider a Gaussian likelihood for two nonnegative parameters. Both have a value of zero in the null
model. We scale each parameter so that the likelihood takes the form of a unit-variance Gaussian with correlation $\rho=\rho_{\mathrm{eff}}$.  We write $x$ for the parameter of interest (e.g.\ the rescaled tensor-to-scalar ratio) and $y$ for the nuisance parameter
(e.g.\ rescaled foreground amplitude). 

For each data realisation, the Gaussian likelihood is centred on the ``unconstrained''
best fit $(\hat x,\hat y)$, i.e.\ that obtained before imposing the bounds.
Across repeated realisations, these best fits scatter around the
true values. To leading order, the covariance of the unconstrained
estimator $\hat{\boldsymbol\theta}=(\hat x,\hat y)^{\rm T}$ in the full model is
\begin{equation}
\left\langle
(\hat{\boldsymbol\theta}-\boldsymbol\theta_0)
(\hat{\boldsymbol\theta}-\boldsymbol\theta_0)^{\rm T}
\right\rangle
=\mathcal I^{-1}(\boldsymbol\theta_0),
\label{eq:fisher_scatter}
\end{equation}
where $\boldsymbol\theta_0=(0,0)^{\rm T}$.
The same Gaussian also gives the local likelihood
\citep{grattonUnderstandingParameterDifferences2020}. Explicitly, we write
\begin{equation}
G(x,y)\propto\exp\left[-\tfrac12(x,y)\Sigma^{-1}(x,y)^{\rm T}\right],
\qquad
\Sigma=\begin{pmatrix}1&\rho\\\rho&1\end{pmatrix}.
\label{eq:toy_gaussian}
\end{equation}
The likelihood for a given realisation is proportional to
$G(x-\hat x,y-\hat y)$. Under the null, the density of the
unconstrained peaks is proportional to $G(\hat x,\hat y)$. The peaks
can fall anywhere in the plane. The bounds $x\geq0$ and $y\geq0$
are applied when analysing each realisation.

\subsection{Maximising versus marginalising}\label{sec:profmarg}

For each simulation generated with $r=0$, BICEP/Keck use CosmoMC to
sample the joint posterior for $r$ and the foreground parameters, in particular the synchrotron amplitude $A_{\mathrm{sync}}$ which is bounded to be nonnegative.
They obtain the marginal posterior for $r$ by integrating over the
foreground parameters, and divide its value at zero by its peak
value. They compare the distribution of these ratios with the Chernoff
reference of Eq.~\eqref{eq:chernoff}
\citep{arrayBICEP2KeckArray2018,collaborationBICEPKeckXIII2021a}.

The profile likelihood in Sec.~\ref{subsec:chernoff} is obtained by
maximising over the nuisance parameters at each value of the parameter
of interest. For the marginal statistic we instead integrate over the nuisance
parameters. Writing them collectively as $\boldsymbol\eta$, we define
\begin{equation}
\begin{aligned}
\lambda_{\rm marg}
&=-2\ln\left[
\frac{L_{\rm marg}(0)}{\max_{x\geq0}L_{\rm marg}(x)}
\right],\\
L_{\rm marg}(x)&=\int \mathcal L(x,\boldsymbol\eta)\,
\pi(\boldsymbol\eta)\,\mathrm d\boldsymbol\eta .
\end{aligned}
\label{eq:lambda_marg}
\end{equation}
The integral runs over the allowed nuisance values and
$\pi(\boldsymbol\eta)$ is their prior.

The marginal posterior for $x$ is obtained by weighting the likelihood
by the joint prior and integrating over the nuisance parameters at
fixed $x$. With the flat priors used here, this posterior is
proportional to $L_{\rm marg}(x)$, so both give the same ratio of the
value at zero to the peak value.

\begin{figure}
\centering
\includegraphics[width=\linewidth]{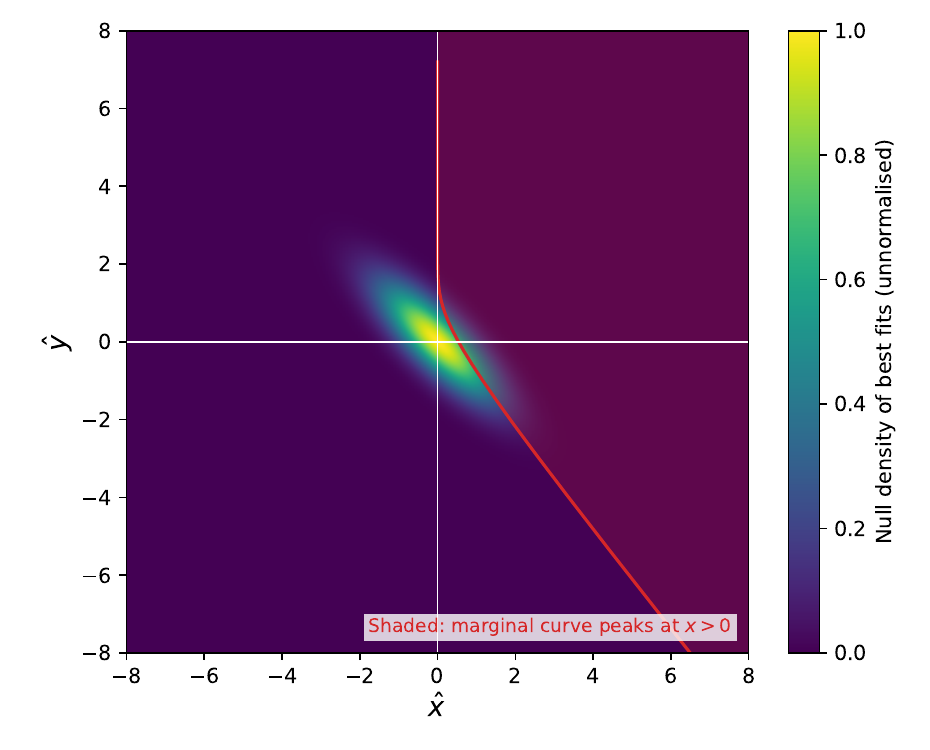}
\caption{Distribution of unconstrained best fits $(\hat x,\hat y)$ for
$\rho=-0.8$. The colour scale is proportional to their null sampling
density. For a given best fit, integrating the likelihood over
$y\geq0$ gives a curve in $x$, whose maximum over
$x\geq0$ is at $x>0$ in the shaded region and at $x=0$ on the other
side of the red line.}
\label{fig:post_cut}
\end{figure}

When the two parameters are uncorrelated, the Gaussian likelihood form separates into
a factor in $x$ and a factor in $y$. Integrating over $y\geq0$ then
multiplies the first factor by a constant, and both $\lambda_{\mathrm{prof}}$ and $\lambda_{\mathrm{marg}}$ have
the Chernoff distribution. For negative correlation, increasing $x$
shifts the peak of the Gaussian in $y$ towards lower values. A smaller
fraction of that Gaussian lies above $y=0$, which can shift the
marginal peak in $x$ to zero. Figure~\ref{fig:post_cut} shows which
unconstrained best fits give a marginal peak at zero for $\rho=-0.8$.

We use $\lambda$ for the value of either (marginal or profile) likelihood ratio statistic in a null
realisation and write
\begin{equation}
S(\Lambda)=P(\lambda\geq\Lambda)
\label{eq:survival}
\end{equation}
for the probability that $\lambda$ reaches or exceeds $\Lambda$. 

To compare with BICEP/Keck, we also introduce the ratio of the likelihood at
zero to its peak value, $R=e^{-\lambda/2}$. For a threshold $q$
between zero and one, the plotted probability is
\begin{equation}
F_R(q)=P(R\leq q)=S(-2\ln q),\qquad 0<q<1.
\label{eq:ratio_cdf}
\end{equation}
If a realisation's profile or marginal likelihood peaks at $x=0$,
then the associated $\lambda=0$ and $R=1$. Let $P_0$ ($=S(0)$) be the fraction
of null realisations that peak at zero. As $q$ approaches unity from
below, $F_R(q)$ approaches $P(R<1)=1-P_0$. The next subsection
calculates $P_0$ for the marginal statistic.

\subsection{Point mass at zero of the marginal statistic}\label{subsec:atom}

When the marginal curve peaks at $x=0$, $\lambda_{\rm marg}=0$. To calculate how often this happens, we
first find which unconstrained best fits give a marginal peak at zero,
then integrate over their distribution under the null.

For a realisation with unconstrained best fit $(\hat x,\hat y)$,
completing the square in $y$ and integrating over $y\geq0$ with a
flat prior gives
\begin{equation}
L_{\rm marg}(x\mid\hat x,\hat y)\propto
\exp\left[-\tfrac12(x-\hat x)^2\right]\,\Phi(w+\kappa x),
\label{eq:marg_analytic}
\end{equation}
where $\Phi$ is the standard normal cumulative distribution function
and
\begin{equation}
w=\frac{\hat y-\rho\hat x}{\sqrt{1-\rho^2}},
\qquad
\kappa=\frac{\rho}{\sqrt{1-\rho^2}}.
\label{eq:w_kappa}
\end{equation}
The factor $\Phi(w+\kappa x)$ gives the fraction of the Gaussian in $y$
that lies above zero at the chosen value of $x$. This is the usual
form of the marginal of a bivariate Gaussian restricted to a
half-plane
\citep[e.g.][]{cartinhourOnedimensionalMarginalDensity1990,zhouMassshiftingPhenomenonTruncated2020a}.

The marginal log-likelihood is strictly concave
(Appendix~\ref{app:atom_derivation}). Its maximum over $x\geq0$ is
therefore at $x=0$ exactly when the slope at zero is nonpositive.
With $\phi$ the standard normal density and $m(z)=\phi(z)/\Phi(z)$,
the slope is
\begin{equation}
\ell'_{\rm marg}(0)=\hat x+\kappa\,m(w).
\label{eq:score_zero}
\end{equation}
The red line in Fig.~\ref{fig:post_cut} is where this slope is zero.

Under the null, $\hat y-\rho\hat x$ has variance $1-\rho^2$ and zero
covariance with $\hat x$. Thus $\hat x$ and $w$ are jointly Gaussian
with zero covariance and unit variances, so they are independent
standard normals. At a given $w$, the probability that the slope is
nonpositive is $P(\hat x\leq-\kappa m(w)\mid w)=\Phi[-\kappa m(w)]$.
Integrating over $w$ gives
\begin{equation}
\begin{aligned}
P_0^{\rm marg}(\rho)&\equiv P(\lambda_{\rm marg}=0)\\
&=\int_{-\infty}^{\infty}\phi(w)\,\Phi\!\left[-\kappa m(w)\right]
\mathrm{d}w .
\end{aligned}
\label{eq:marg_atom}
\end{equation}
We evaluate this one-dimensional integral numerically. At $\rho=0$,
$\kappa=0$ and the probability is $1/2$. As $\rho$ increases, so does
$\kappa$. Since $m(w)$ is positive, the probability is above $1/2$
for negative correlation and below $1/2$ for positive correlation.

\subsection{Numerical evaluation of the full distribution}
\label{sec:gridmethod}

Equation~\eqref{eq:marg_atom} gives only the point mass at
$\lambda_{\rm marg}=0$, and there is no simple closed form for the rest of
the distribution. We compute it, without having to simulate realisations, using
the fact that in the Gaussian model every realisation has the same
likelihood shape. The likelihood for a realisation with unconstrained
best fit $(\hat x,\hat y)$ is $G(x-\hat x,y-\hat y)$, and the best fits
themselves have density $G(\hat x,\hat y)$ (Sec.~\ref{sec:toy}). A
single array of $G$ on a grid therefore describes every likelihood and
how often it occurs, and the null distribution follows deterministically,
without sampling noise.

We take a square grid with $N$ equally spaced values between $-8$ and
$8$ in each coordinate. Each grid point $(\hat x,\hat y)$ represents one
realisation and is given a weight proportional to $G(\hat x,\hat y)$,
with the weights normalised to sum to one. For that realisation,
integrating over $y\geq0$ with a flat prior gives
\begin{equation}
L_{\rm marg}(x)\propto\int_{-\hat y}^{\infty}G(x-\hat x,y')\,\mathrm dy',
\label{eq:grid_marg}
\end{equation}
which depends only on $x-\hat x$ and $\hat y$. One cumulative sum of the
grid along $y$, from large $y$ downwards, therefore gives the marginalised
posterior for all realisations at once: the curve for $(\hat x,\hat y)$ is
the cumulative sum at $y=-\hat y$, shifted by $\hat x$ in $x$. Its
maximum over $x\geq0$, taken over grid values of $x$, gives
$\lambda_{\rm marg}$ at that grid point. This does not use the slope in
Eq.~\eqref{eq:score_zero}, so comparing the grid estimate of $P_0$ with
Eq.~\eqref{eq:marg_atom} checks that equation independently.

The estimate of $S(\Lambda)$ is the total weight of grid points with
$\lambda\geq\Lambda$, accumulated here in bins of width $0.004$ in $\lambda$,
and the estimate of $P_0$ is the total weight of points with
$\lambda=0$. Because the maximum over $x$ is taken on the grid, this simple
estimate of $P_0$ exceeds the exact value by an amount proportional to
the grid spacing. For the grid with $N=4096$ used below, the excess is
at most $2\times10^{-3}$, small compared with the differences in $P_0$
between the correlations we consider. Appendix~\ref{app:grid_convergence}
compares the grid estimate with Eq.~\eqref{eq:marg_atom}.

The profile statistic follows from the same grid, with the maxima over
$y\geq0$ at each $x$, and over the quadrant, found analytically for each
grid point. For $\rho\geq0$ this can be compared with the known
distribution of Eq.~\eqref{eq:saluccigeneral}, which checks the method.
For $\rho<0$, where Eq.~\eqref{eq:saluccigeneral} is not a probability
distribution (Sec.~\ref{sec:saluccirho}), the grid continues to give the profile
distribution.

\subsection{Results for the Gaussian model}

\begin{figure*}
\centering
\includegraphics[width=\textwidth]{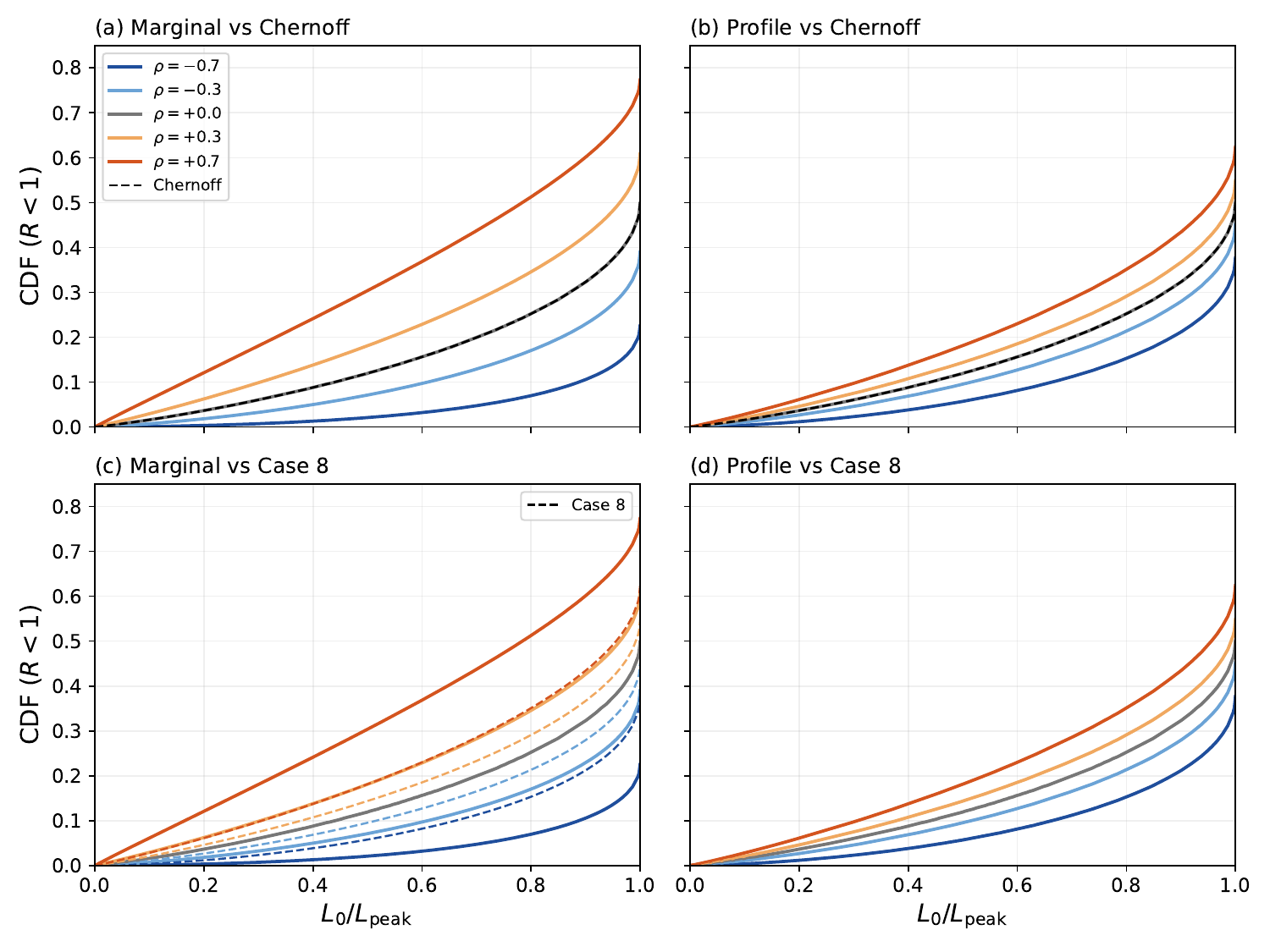}
\caption{Null distributions of the marginal and profile statistics in
the Gaussian model with two nonnegative parameters. Curves show the
cumulative distribution function (CDF) of the likelihood ratio
$R=L_0/L_{\rm peak}$, i.e.\ $F_R$ of Eq.~\eqref{eq:ratio_cdf}.
Solid curves are computed using the grid. Blue curves have $\rho<0$, the
grey curve has $\rho=0$, and orange curves have $\rho>0$. Dashed curves
show the Chernoff reference in panels (a,b) and the Case~8 expression
of Eq.~\eqref{eq:saluccigeneral} in panels (c,d). For $\rho<0$, the
latter expression has a negative $\chi_2^2$ weight and is shown for comparison
only.}
\label{fig:biceptype_multi}
\end{figure*}

Figure~\ref{fig:biceptype_multi} shows the null distributions of the
marginal and profile statistics for five values of $\rho$, computed on
the grid of Sec.~\ref{sec:gridmethod} with $N=4096$. The horizontal
axis is the ratio $R$ defined in Sec.~\ref{sec:profmarg}. Each curve
approaches $1-P_0$ at its right-hand end. At $\rho=0$ both statistics
have the Chernoff distribution.

Table~\ref{tab:p0_gaussian} lists $P_0$ for both statistics at the
values of $\rho$ in Fig.~\ref{fig:biceptype_multi}. The dependence on
$\rho$ is stronger for the marginal statistic than for the profile
statistic. For example, at $\rho=-0.7$ about $77$ per cent of the
marginal curves peak at zero, compared with $62$ per cent of the
profile curves.

\begin{table}
\centering
\caption{Fraction of null realisations whose curve peaks at zero in
the Gaussian model, for the marginal statistic
(Eq.~\ref{eq:marg_atom}) and the profile statistic
(Eq.~\ref{eq:profile_atom}).}
\label{tab:p0_gaussian}
\begin{tabular}{rcc}
\hline
$\rho$ & $P_0^{\rm marg}$ & $P_0^{\rm prof}$ \\
\hline
$-0.7$ & $0.774$ & $0.623$ \\
$-0.3$ & $0.610$ & $0.548$ \\
$0$    & $0.500$ & $0.500$ \\
$0.3$  & $0.390$ & $0.452$ \\
$0.7$  & $0.226$ & $0.377$ \\
\hline
\end{tabular}
\end{table}

For $\rho\geq0$, the profile grid computation agrees with the mixture distribution of
Eq.~\eqref{eq:saluccigeneral}. For $\rho<0$, as discussed above, Eq.~\eqref{eq:saluccigeneral} does not describe a probability
distribution. Using it nonetheless gives
curves within about $10^{-3}$ of those from the grid in terms of cumulative probability. However,
at $\rho=-0.7$  it returns a negative probability for values of $R<0.013$ ($\lambda>8.7$). The profile fraction at zero
agrees with Eq.~\eqref{eq:profile_atom} for both signs of $\rho$.

\section{Application to CMB $B$-mode likelihoods}
\label{sec:cmb_likelihoods}
We now compare these predictions with simulations of a bandpower
likelihood, then examine the correlations near the null in the
public BICEP/Keck likelihoods.
\subsection{A minimal bandpower model}
\label{subsec:sims}
We test the Gaussian-model prediction of Sec.~\ref{sec:toy} on simulated
multifrequency bandpowers. Each realisation is analysed with two
likelihoods, one of Hamimeche--Lewis (HL) type \citep{hamimecheLikelihoodAnalysisCMB2008} and the other a Gaussian with fixed covariance,
and we compare the resulting null distributions with the prediction.

We use the three main BK18 frequency bands, 95, 150 and 220\,GHz. In
each bin $b$, the $3\times3$ matrix of auto- and cross-spectra is
modelled as
\begin{equation}
\begin{split}
\mathbf C_b(\theta)={}&\mathbf C_b^{\rm lens}+r\,\mathbf C_b^{\rm tens}
+A_{\rm dust}\mathbf C_b^{\rm dust}\\
&+A_{\rm sync}\mathbf C_b^{\rm sync}+\mathbf N_b,
\end{split}
\label{eq:bandpower_model}
\end{equation}
with $\theta=(r,A_{\rm dust},A_{\rm sync})$. Tensor and lensing spectra
are calculated with CAMB  \citep{Lewis:1999bs} at the cosmological parameters used by BK18.
The tensor template is computed assuming $n_t=0$. The dust
and synchrotron templates have unit amplitude at $\ell=80$, at 353 and
23\,GHz respectively, with fixed spectral shapes and the released
bandpasses. The noise $\mathbf N_b$ is independent between frequencies,
with amplitudes based on the BK18 release. All spectra are
$D_\ell=\ell(\ell+1)C_\ell/(2\pi)$ in thermodynamic CMB units. The
signal templates are averaged over nine bins of width 35 between
$\ell=20$ and $334$, with weights proportional to $2\ell+1$, and the
noise is evaluated at the bin centres. The parameter values used in the simulations are listed
in Appendix~\ref{app:bandpower_details}.

The null model is $\theta_0=(0,\,3.75\,\mu{\rm K}^2,\,0)$, the BK18 null
simulation input \citep{collaborationBICEPKeckXIII2021a}, so $r$ and
$A_{\rm sync}$ are on their boundaries and $A_{\rm dust}$ is interior.
In each bin we draw, independently,
\begin{equation}
\hat{\mathbf C}_b\sim\frac{1}{\nu_b}
\operatorname{Wishart}\big[\mathbf C_b(\theta_0),\nu_b\big],
\end{equation}
with
\begin{equation}
\nu_b=\operatorname{round}\Big[f_{\rm sky}\sum_{\ell\in b}(2\ell+1)\Big]
\end{equation}
and $f_{\rm sky}=0.01$. This is an idealised survey in which all three
frequencies share the same $\nu_b$ Gaussian modes in each bin. Its
signal and noise levels are close to those of BK18, but it does not
model the frequency- and bin-dependent sky coverage of BK18.

The HL likelihood uses the
eigenvalues $z_{b,i}$ of
$\mathbf C_b(\theta)^{-1/2}\hat{\mathbf C}_b\mathbf C_b(\theta)^{-1/2}$
to compare the observed and model spectra. Applying the transformation
\begin{equation}
g(z)=\operatorname{sign}(z-1)\sqrt{2(z-\ln z-1)}
\end{equation}
gives, summing over bins $b$ and the three eigenvalues $i$,
\begin{equation}
-2\ln\mathcal L_{\rm HL}(\theta)
=\sum_b\frac{\nu_b}{2}\sum_i[g(z_{b,i})]^2,
\label{eq:hl_transform}
\end{equation}
up to a constant depending only on the data. For the Wishart draws used
here this is the exact likelihood.

For the Gaussian likelihood, let $\mathbf d_b$ contain the six distinct
elements of $\hat{\mathbf C}_b$ and $\mathbf m_b(\theta)$ the
corresponding elements of $\mathbf C_b(\theta)$. We use
\begin{equation}
\begin{aligned}
-2\ln\mathcal L_{\rm G}(\theta)
&=\sum_b\Delta\mathbf d_b^{\rm T}\mathbf M_b^{-1}\Delta\mathbf d_b,\\
\Delta\mathbf d_b&=\mathbf d_b-\mathbf m_b(\theta),
\end{aligned}
\label{eq:bandpower_gaussian}
\end{equation}
where $\mathbf M_b$ is the covariance of $\mathbf d_b$ evaluated at
$\theta_0$, including correlations between the six spectra, and held
fixed during fitting (Appendix~\ref{app:bandpower_details}). Since
$\mathbf m_b(\theta)$ is linear in $\theta$, this likelihood is Gaussian
in parameter space before the boundaries are imposed. Applying both
likelihoods to the same realisations isolates the effect of the
likelihood choice on the boundary statistic.

\subsection{The null correlation and its local Gaussian description}
\label{subsec:local_corr_diagnostics}
For this model the expected information at the null is
\begin{equation}
\mathcal I_{ij}=\frac12\sum_b\nu_b\operatorname{Tr}
\left[\mathbf C_b^{-1}(\theta_0)\,\partial_i\mathbf C_b\,
\mathbf C_b^{-1}(\theta_0)\,\partial_j\mathbf C_b\right],
\label{eq:bandpower_fisher}
\end{equation}
where $\partial_i\mathbf C_b=\partial\mathbf C_b/\partial\theta_i$. The
boundary parameters are $\boldsymbol\psi=(r,A_{\rm sync})$, and
$A_{\rm dust}$ is an interior nuisance (its input value lies about nine
standard deviations above zero). The $\boldsymbol\psi$ block of $\mathcal I^{-1}$,
Eq.~\eqref{eq:schur}, gives $\sigma_r=0.01196$ and
$\rho_{\rm eff}=-0.680$ between $r$ and $A_{\rm sync}$. Both components
add power, so an increase in one can be partly offset by a decrease in
the other, which anticorrelates them. Note that with only three frequencies, this model has less independent information on
synchrotron emission than that used in the released BICEP/Keck likelihood, and its foreground model and survey weighting also differ.

Across 800 independent null realisations, the unconstrained HL best fits
have scatter $\sigma(\hat r)=0.01174$ and a correlation of $-0.677$ between
$\hat r$ and $\hat A_{\rm sync}$, consistent with Eq.~\eqref{eq:fisher_scatter}. Both agree with predictions from $\mathcal I^{-1}$
within a Monte Carlo uncertainty of about 2.5 per cent on $\sigma$ and
$0.02$ on the correlation (see Appendix~\ref{app:bandpower_details},
Fig.~\ref{fig:mle}). 

\subsection{Null distributions in the bandpower model}
\label{subsec:profile_marginal_sims}
For both likelihoods we
use flat priors on $0\le A_{\rm dust}\le A_{\rm dust,0}+20\sigma_{A_{\rm dust}}$
and $0\le A_{\rm sync}\le12\sigma_{A_{\rm sync}}$, with the standard
deviations from $\mathcal I^{-1}$.
\begin{figure*}
\centering
\includegraphics[width=\textwidth]{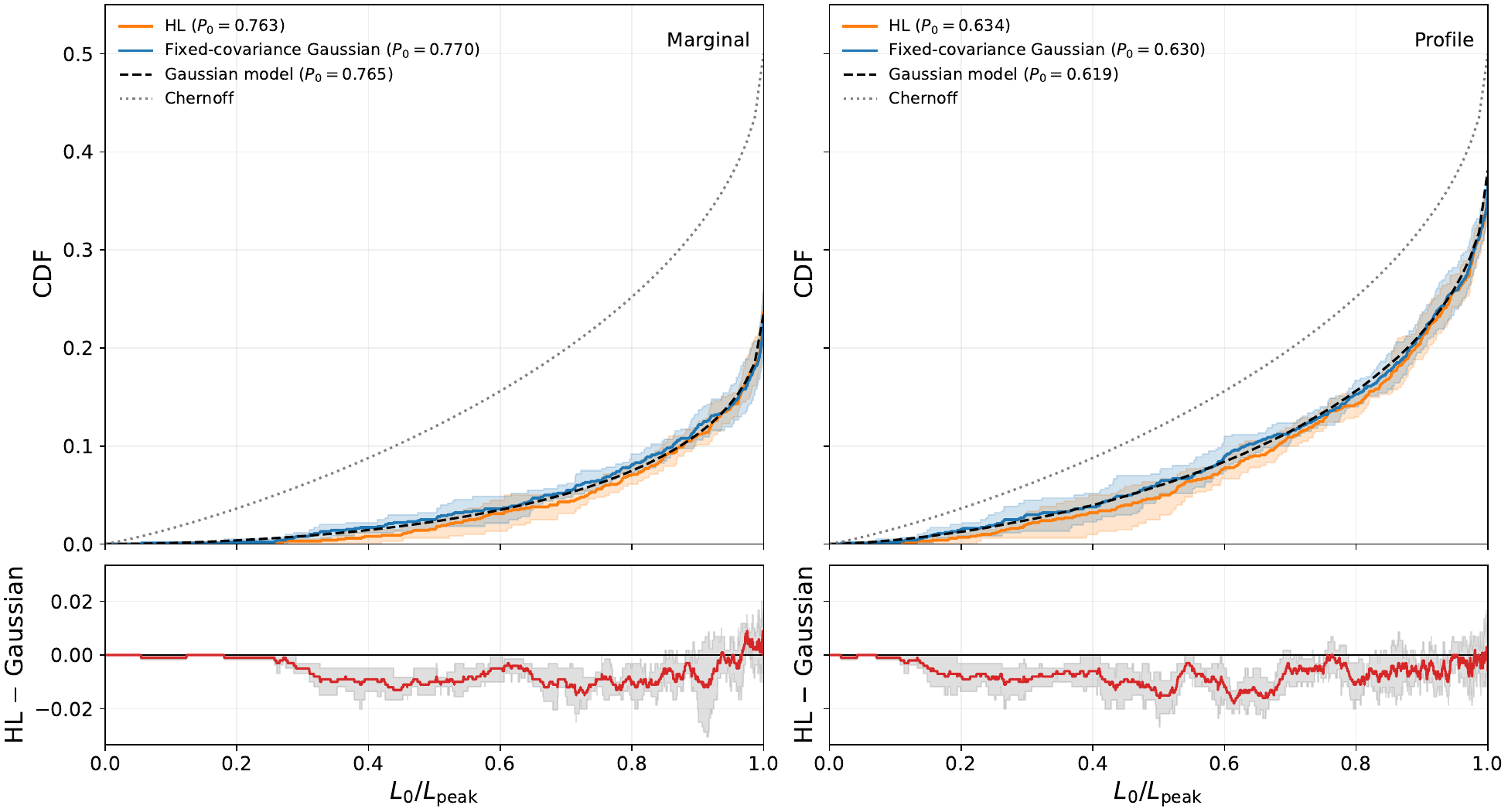}
\caption{Null distributions of the marginal (left) and profile (right)
statistics in the bandpower model, with $r=A_{\rm sync}=0$ and
$\rho_{\rm eff}=-0.680$. Upper panels show the HL and fixed-covariance
Gaussian likelihoods applied to the same bandpowers, with the
Gaussian-model prediction of Sec.~\ref{sec:toy} and the Chernoff
reference. Curves show the CDF of $R=L_0/L_{\rm peak}$ over $R<1$,
$F_R$ of Eq.~\eqref{eq:ratio_cdf}. Each curve approaches $1-P_0$ at its right-hand
end, and $P_0$ values are given in the legend. Lower panels show the difference between
the HL and Gaussian curves. The solid lines show the averages computed over the five groups of 200 realisations. Shading spans the 16th--84th percentiles across groups,
using the difference within each group in the lower panels.}
\label{fig:survival_sim}
\end{figure*}
We analyse five groups of 200 null realisations each with both likelihoods.
Pooling the 1000 realisations gives
\begin{equation}
\begin{aligned}
P_{\rm HL}(\lambda_{\rm marg}=0) &= 0.763\pm0.013,\\
P_{\rm G}(\lambda_{\rm marg}=0)  &= 0.770\pm0.013,
\end{aligned}
\label{eq:pmarg_sim}
\end{equation}
where the uncertainties are binomial standard errors. Both agree with
the Gaussian-model prediction $P_0^{\rm marg}=0.765$ at
$\rho_{\rm eff}=-0.680$, and are well above the Chernoff value of $0.5$.
For the same bandpowers, $P_0$ is lower for HL by $0.007$, with a
standard error of $0.006$ on this paired difference, so the two
likelihoods agree within the simulation uncertainty. The continuous
parts of the distributions differ slightly (left panels of
Fig.~\ref{fig:survival_sim}). At $R=0.5$ the HL curve is lower by
$0.010\pm0.0035$. The likelihood choice therefore changes the continuous
part of the distribution at the per cent level, while $P_0$ agrees at
this precision.

To check the profile prediction of Eq.~\eqref{eq:profile_atom}, we also
compute the profile statistic for the same realisations, obtaining
\begin{equation}
\begin{aligned}
P_{\rm HL}(\lambda_{\rm prof}=0) &= 0.634\pm0.015,\\
P_{\rm G}(\lambda_{\rm prof}=0)  &= 0.630\pm0.015.
\end{aligned}
\end{equation}
These agree with $P_0^{\rm prof}=0.619$ within the simulation
uncertainty (right panels of Fig.~\ref{fig:survival_sim}).

\subsection{Boundary correlations in the BICEP/Keck likelihoods}
\label{subsec:bk18_diagnostics}

The bandpower simulations test our Gaussian-model prediction in a
semi-realistic setting. We now ask whether the correlations that produce the
effect are present in the public BICEP/Keck likelihoods. We do this by measuring
the local correlations between $r$ and bounded foreground parameters at the position of the null model.

In their pipeline validations, BK18 report that 60 per cent of 200 null
marginal $r$ curves peak at zero. BK15 report 53 per cent in their
baseline and 72 per cent when dust decorrelation is allowed
\citep{collaborationBICEPKeckXIII2021a,arrayBICEP2KeckArray2018}. With
200 simulations the binomial standard error is about 3.5 per cent, so
the BK18 value and the BK15 value with decorrelation lie 2.8 and 6
standard errors above one half, while the BK15 baseline is consistent
with it. These results motivate examining the synchrotron boundary in
BK18 and the boundary on dust decorrelation in BK15.

To predict $P_0$ for the BK null simulations, we need the covariance of
their unconstrained best fits, which Eq.~\eqref{eq:fisher_scatter}
gives as the inverse Fisher matrix at the null model. We
calculate it from the public likelihood without running simulations,
by replacing the measured bandpowers with their expectation over null
realisations. For every map pair these are
\begin{equation}
\bar B_b^{ij}(\theta_0)
 =\sum_\ell W_{b\ell}^{ij}D_\ell^{ij}(\theta_0),
\label{eq:bk_mean_bandpowers}
\end{equation}
where $W_{b\ell}^{ij}$ is the released window function and
$D_\ell^{ij}=\ell(\ell+1)C_\ell^{ij}/(2\pi)$ is the predicted spectrum,
including CMB and foregrounds, at the null simulation inputs of BK15
and BK18: $r=A_{\rm sync}=0$, $A_{\rm dust}=3.75\,\mu{\rm K}^2$,
$\alpha_{\rm dust}=-0.4$ and $\beta_{\rm dust}=1.6$, with perfectly
correlated dust emission across frequencies. As in the BK
likelihoods, the dust and synchrotron amplitudes are the values of
$D_{80}$ in $\mu{\rm K}^2$ at 353 and 23\,GHz respectively. Apart from the
bandpowers themselves, everything is taken from each release: the
cosmology, bandpasses, noise $N_b^{ij}$, bandpower covariance and HL
fiducial spectra.

The HL likelihood compares the expected total spectra
$\bar C_b^{ij}=\bar B_b^{ij}+N_b^{ij}$ with the model spectra. Since
these data equal the model at $\theta_0$, the curvature there,
\begin{equation}
\mathcal I^{\rm b}_{ij}
=-\left.\partial_i\partial_j\ln\mathcal L_{\rm HL}
 (\theta;\bar C(\theta_0))\right|_{\theta_0},
\label{eq:bk_mean_curvature}
\end{equation}
depends only on how the model bandpowers change with the parameters and
on the released bandpower covariance. It is therefore the Fisher matrix
of the BK likelihood at the null. We reduce over the three interior
dust parameters with Eq.~\eqref{eq:schur}, and $\rho_{\rm eff}$ is the
correlation of the resulting covariance of the boundary parameters, as
in Sec.~\ref{sec:saluccirho}.

We fix the synchrotron indices at $\alpha_{\rm s}=-0.6$ and
$\beta_{\rm s}=-3.1$ and set the dust--synchrotron correlation to
$\epsilon=0$. With $A_{\rm sync}=0$ at the null, the indices do not
affect the expected bandpowers and are not constrained by them.

\begin{figure*}
\centering
\hfill
\begin{subfigure}[b]{0.48\textwidth}
\centering
\includegraphics[width=\linewidth]{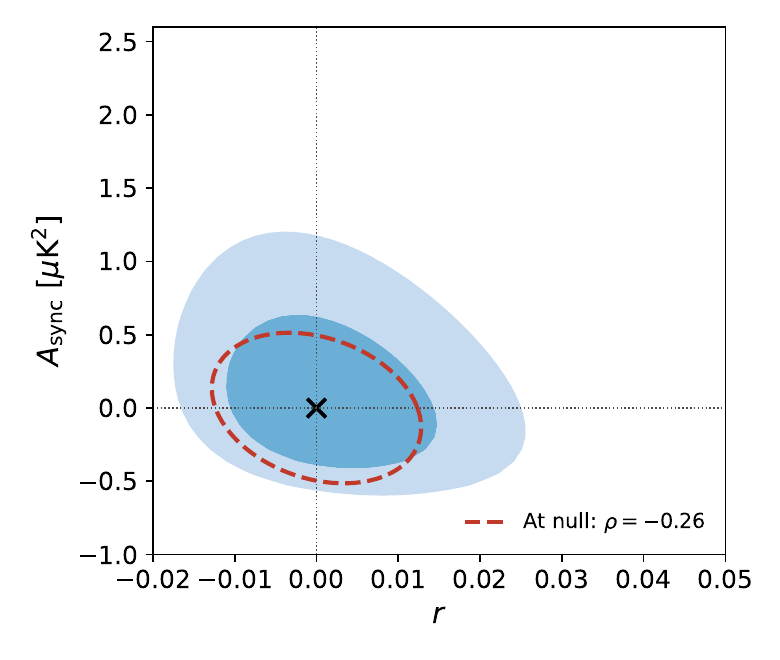}
\caption{Null mean bandpowers.}
\label{fig:bk18_hl_mean}
\end{subfigure}
\begin{subfigure}[b]{0.48\textwidth}
\centering
\includegraphics[width=\linewidth]{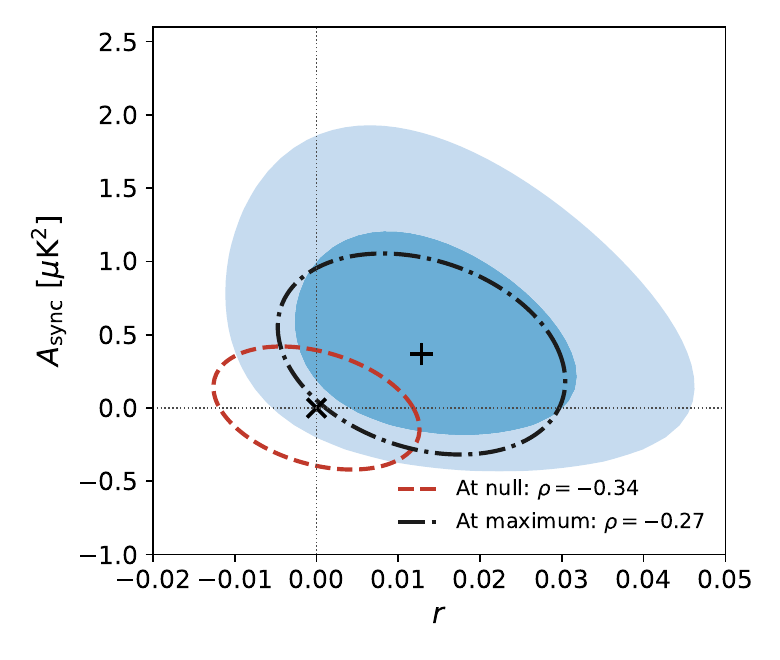}
\caption{Observed bandpowers.}
\label{fig:bk18_hl_observed}
\end{subfigure}
\caption{BK18 HL likelihood in $(r,A_{\rm sync})$ for (a) the null
mean and (b) the observed bandpowers, marginalising over the three dust
parameters with flat priors. Shading shows $\Delta\chi^2=2.30$ and
$6.17$. Ellipses show the local Gaussians, at a level of $\Delta\chi^2=2.30$, from the joint Hessian.
They are evaluated at $r=A_{\rm sync}=0$ (cross) in both panels, and also at
the maximum (plus) in (b). The axes extend below zero to show the shape
across the boundaries.}
\label{fig:bk18_hl}
\end{figure*}

For the BK18 null mean bandpowers, the boundary parameters are
$\psi=(r,A_{\rm sync})$, and the reduced curvature of
Eq.~\eqref{eq:bk_mean_curvature} gives
\begin{equation}
\rho_{\rm eff}\simeq-0.260.
\label{eq:bk18_rho_null}
\end{equation}
Figure~\ref{fig:bk18_hl_mean} shows the corresponding likelihood and a representation of the curvature at the null. In the Gaussian model of Sec.~\ref{sec:toy}, Eq.~\eqref{eq:marg_atom}
then gives
\begin{equation}
P_0^{\rm marg}\simeq0.595,
\label{eq:bk18_mean_prediction}
\end{equation}
above the Chernoff value of one half and comparing well with the 60 per cent found by BK18.
The correlation is sensitive to the assumed synchrotron spectrum.
Fixing $\beta_{\rm s}=-3.4$ or $-2.8$ gives $\rho_{\rm eff}=-0.14$ or $-0.41$
respectively, because $\beta_{\rm s}$ sets how far the power added at
nonzero $A_{\rm sync}$ can be traded against $r$.

Figure~\ref{fig:bk18_hl_observed} shows the likelihood for the observed
BK18 bandpowers. It is not used for the prediction above, which
concerns the null simulations, but it shows that an anticorrelation is
also present for the real data. To investigate the Gaussianity of the posterior we calculate $\rho_{\rm eff}$ at both the null and the best fit. At $r=A_{\rm sync}=0$ we find $\rho_{\rm eff}\simeq-0.34$. The observed likelihood peaks away
from this point, at $r\simeq0.013$ and $A_{\rm sync}\simeq0.37$, where
we find $\rho_{\rm eff}=-0.27$.

\subsection{Dust decorrelation in BK15}
\label{subsec:decorrelation}

The dust decorrelation parameter $\Delta_{\rm d}$ is the correlation
ratio between 217 and 353\,GHz at $\ell=80$. A polarisation pattern independent of frequency gives $\Delta_{\rm d}=1$, the upper boundary of its
physical range. The BK15 null simulations use this value. Writing
$u=1-\Delta_{\rm d}$ places both $r$ and $u$ on lower boundaries at the
null, with $r,u\ge0$ and $\rho(r,u)=-\rho(r,\Delta_{\rm d})$.

We calculate the curvature using the same null mean bandpowers and the decorrelation model of the BK15 likelihood, retaining
$\psi=(r,A_{\rm sync},u)$. Derivatives with respect to $u$ at the null are computed in a one-sided manner, to stay within the physical range that the likelihood is defined for.
The resulting correlation is
$\rho(r,u)\simeq-0.446$, which is further from zero than
$\rho(r,A_{\rm sync})\simeq-0.110$ in this BK15 case.

Using this correlation in the Gaussian model of Sec.~\ref{sec:toy},
extended to two bounded nuisances
(Appendix~\ref{app:three_boundary_reference}) and integrating over
both, gives $P_0^{\rm marg}\simeq0.701$, compared with $0.538$ when
$\Delta_{\rm d}$ is fixed, see Table~\ref{tab:bk_correlations}. The predicted increase is similar to that found in the null simulations of BK15 mentioned above.

\begin{table}
\centering
\caption{Local correlations at the null mean bandpowers and the
corresponding Gaussian-model predictions of $P_0^{\rm marg}$, under the
fixed foreground assumptions stated in the text. Here $s=A_{\rm sync}$
and $u=1-\Delta_{\rm d}$. The three interior dust parameters are reduced
through Eq.~\eqref{eq:schur}. With $\Delta_{\rm d}$ fixed,
$P_0^{\rm marg}$ follows Eq.~\eqref{eq:marg_atom}. With $\Delta_{\rm d}$
free, it follows Appendix~\ref{app:three_boundary_reference}.}
\label{tab:bk_correlations}
\setlength{\tabcolsep}{4pt}
\begin{tabular}{llrrr}
\hline
Data & $\Delta_{\rm d}$ & $\rho(r,s)$ & $\rho(r,u)$ & $P_0^{\rm marg}$ \\
\hline
BK18 & Fixed & $-0.260$ & --- & $0.595$ \\
BK15 & Fixed & $-0.106$ & --- & $0.538$ \\
BK15 & Free & $-0.110$ & $-0.446$ & $0.701$ \\
\hline
\end{tabular}
\end{table}

The published BK15 analyses also include foreground priors and allow
$\epsilon$ to vary in the baseline, fixing it to zero when decorrelation
is freed. Our correlations condition on fixed synchrotron indices and
$\epsilon=0$ in both cases. Priors on the synchrotron indices influence
the marginal curve through the likelihood at nonzero amplitude.
The accuracy of these Gaussian reference predictions for the BK pipelines
depends on the treatment of foreground priors and the likelihood shape away
from the null.

\section{Discussion and conclusions}
\label{sec:conclusions}

In this work we have studied the null distribution of likelihood
statistics when the parameter of interest and a nuisance parameter are
both bounded. The usual reference, a best fit on the boundary half the
time, assumes that only the parameter of interest is at a boundary. When
a correlated nuisance parameter is also bounded, the fraction instead
depends on the correlation between them. This is the situation in the
BICEP/Keck analyses, where $r$ is anticorrelated with bounded foreground
parameters. Our Gaussian model predicts that 60 per cent of BK18 null simulations
have marginal curves peaking at $r=0$, and 54 or 70 per cent for BK15
with decorrelation fixed or free, close to the 60, 53 and 72 per cent
found by the BICEP/Keck Collaboration. The excess over one half is therefore what the
correlations in the likelihood lead us to expect (although the predicted
fraction depends on the assumed synchrotron spectrum).

Because the fraction depends on the shape of the likelihood, more sensitive data will not by themselves necessarily remove this
effect. It weakens when the data break the degeneracy between $r$
and the foregrounds, or constrain a foreground amplitude well away from
zero. Similar effects may arise in other searches near a physical limit,
for example neutrino mass constraints with non-phantom dark energy
\citep{vagnozziNeutrinoMassDarkEnergy2018}.

For such analyses, the Gaussian model provides a simple reference for
validating pipelines; in null simulations the fraction of best fits on the boundary may be compared with its predictions rather than one half. For input it requires only the correlation of the bounded
parameters at the null. In our bandpower experiment the simple model agreed with
the full HL likelihood within the simulation error. We also saw that the reference distribution is particular to the statistic being tested, the marginal and profile statistics
having different null distributions, and both depending on the nuisance
priors.
\section*{Acknowledgements}

We would like to thank members of the BICEP/Keck team for bringing our attention to this issue and for helpful discussions on this topic. 
We thank Kevin Wolz for useful comments and discussions. This work used the Swirles high-performance computing facility at DAMTP, University of Cambridge.
 We acknowledge support from EPSRC ExCALIBUR H\&SE grant EP/Y028082/1 and STFC Astronomy Consolidated Grant ST/X001113/1. G.K.
  acknowledges support from the STFC Centre for Doctoral Training in Data Intensive Science under grant ST/W006812/1.

\bibliographystyle{mnras}
\bibliography{references}

@article{wilksLargeSampleDistributionLikelihood1938,
    title = {The {Large}-{Sample} {Distribution} of the {Likelihood} {Ratio} for {Testing} {Composite} {Hypotheses}},
    volume = {9},
    issn = {0003-4851, 2168-8990},
    url = {https://projecteuclid.org/journals/annals-of-mathematical-statistics/volume-9/issue-1/The-Large-Sample-Distribution-of-the-Likelihood-Ratio-for-Testing/10.1214/aoms/1177732360.full},
    doi = {10.1214/aoms/1177732360},
    number = {1},
    urldate = {2025-08-05},
    journal = {The Annals of Mathematical Statistics},
    publisher = {Institute of Mathematical Statistics},
    author = {Wilks, S. S.},
    month = mar,
    year = {1938},
    pages = {60--62},
}

@article{chernoffDistributionLikelihoodRatio1954,
    title = {On the {Distribution} of the {Likelihood} {Ratio}},
    volume = {25},
    issn = {0003-4851, 2168-8990},
    url = {https://projecteuclid.org/journals/annals-of-mathematical-statistics/volume-25/issue-3/On-the-Distribution-of-the-Likelihood-Ratio/10.1214/aoms/1177728725.full},
    doi = {10.1214/aoms/1177728725},
    number = {3},
    urldate = {2025-08-05},
    journal = {The Annals of Mathematical Statistics},
    publisher = {Institute of Mathematical Statistics},
    author = {Chernoff, Herman},
    month = sep,
    year = {1954},
    pages = {573--578},
}

@article{grattonUnderstandingParameterDifferences2020,
    title = {Understanding parameter differences between analyses employing nested data subsets},
    volume = {499},
    issn = {0035-8711, 1365-2966},
    url = {http://arxiv.org/abs/1911.07754},
    doi = {10.1093/mnras/staa2996},
    number = {3},
    urldate = {2025-08-05},
    journal = {Monthly Notices of the Royal Astronomical Society},
    author = {Gratton, Steven and Challinor, Anthony},
    month = oct,
    year = {2020},
    note = {arXiv:1911.07754 [astro-ph]},
    pages = {3410--3416},
}

@article{collaborationBICEPKeckXIII2021a,
    title = {{BICEP} / {Keck} {XIII}: {Improved} {Constraints} on {Primordial} {Gravitational} {Waves} using {Planck}, {WMAP}, and {BICEP}/{Keck} {Observations} through the 2018 {Observing} {Season}},
    volume = {127},
    issn = {0031-9007, 1079-7114},
    shorttitle = {{BICEP} / {Keck} {XIII}},
    url = {http://arxiv.org/abs/2110.00483},
    doi = {10.1103/PhysRevLett.127.151301},
    number = {15},
    urldate = {2025-08-05},
    journal = {Physical Review Letters},
    author = {{BICEP/Keck Collaboration}},
    month = oct,
    year = {2021},
    note = {arXiv:2110.00483 [astro-ph]},
    pages = {151301},
}

@article{hamimecheLikelihoodAnalysisCMB2008,
    title = {Likelihood {Analysis} of {CMB} {Temperature} and {Polarization} {Power} {Spectra}},
    volume = {77},
    issn = {1550-7998, 1550-2368},
    url = {http://arxiv.org/abs/0801.0554},
    doi = {10.1103/PhysRevD.77.103013},
    number = {10},
    urldate = {2025-09-24},
    journal = {Physical Review D},
    author = {Hamimeche, Samira and Lewis, Antony},
    month = may,
    year = {2008},
    note = {arXiv:0801.0554 [astro-ph]},
    pages = {103013},
}

@article{selfAsymptoticPropertiesMaximum1987,
    title = {Asymptotic {Properties} of {Maximum} {Likelihood} {Estimators} and {Likelihood} {Ratio} {Tests} {Under} {Nonstandard} {Conditions}},
    volume = {82},
    issn = {0162-1459},
    url = {https://www.jstor.org/stable/2289471},
    doi = {10.2307/2289471},
    number = {398},
    urldate = {2025-12-12},
    journal = {Journal of the American Statistical Association},
    publisher = {[American Statistical Association, Taylor \& Francis, Ltd.]},
    author = {Self, Steven G. and Liang, Kung-Yee},
    year = {1987},
    pages = {605--610},
}

@article{kopylevAsymptoticDistributionLikelihood2011,
    title = {On the asymptotic distribution of likelihood ratio test when parameters lie on the boundary},
    volume = {73},
    issn = {0976-8386},
    url = {https://www.jstor.org/stable/23885131},
    number = {1},
    urldate = {2026-02-25},
    journal = {Sankhyā: The Indian Journal of Statistics, Series B},
    publisher = {Springer},
    author = {Kopylev, Leonid and Sinha, Bimal},
    year = {2011},
    pages = {20--41},
}

@misc{salucciNoteAsymptoticDistribution2025,
    title = {A note on the asymptotic distribution of the {Likelihood} {Ratio} {Test} statistic under boundary conditions},
    url = {http://arxiv.org/abs/2509.00223},
    doi = {10.48550/arXiv.2509.00223},
    urldate = {2026-03-11},
    publisher = {arXiv},
    author = {{Bertinelli Salucci}, Clara and Kvellestad, Anders and {De Bin}, Riccardo},
    month = aug,
    year = {2025},
    note = {arXiv:2509.00223 [math]},
}

@article{kamionkowskiProbePrimordialGravity1997,
    title = {A {Probe} of {Primordial} {Gravity} {Waves} and {Vorticity}},
    volume = {78},
    copyright = {http://link.aps.org/licenses/aps-default-license},
    issn = {0031-9007, 1079-7114},
    url = {https://link.aps.org/doi/10.1103/PhysRevLett.78.2058},
    doi = {10.1103/PhysRevLett.78.2058},
    language = {en},
    number = {11},
    urldate = {2026-04-06},
    journal = {Physical Review Letters},
    author = {Kamionkowski, Marc and Kosowsky, Arthur and Stebbins, Albert},
    month = mar,
    year = {1997},
    pages = {2058--2061},
}

@article{seljakSignatureGravityWaves1997a,
    title = {Signature of {Gravity} {Waves} in {Polarization} of the {Microwave} {Background}},
    volume = {78},
    issn = {0031-9007, 1079-7114},
    url = {http://arxiv.org/abs/astro-ph/9609169},
    doi = {10.1103/PhysRevLett.78.2054},
    number = {11},
    urldate = {2025-09-13},
    journal = {Physical Review Letters},
    author = {Seljak, Uros and Zaldarriaga, Matias},
    month = mar,
    year = {1997},
    note = {arXiv:astro-ph/9609169},
    pages = {2054--2057},
}

@article{collaborationSimonsObservatoryScience2019,
    title = {The {Simons} {Observatory}: {Science} goals and forecasts},
    volume = {2019},
    issn = {1475-7516},
    shorttitle = {The {Simons} {Observatory}},
    url = {http://arxiv.org/abs/1808.07445},
    doi = {10.1088/1475-7516/2019/02/056},
    number = {02},
    urldate = {2025-02-24},
    journal = {Journal of Cosmology and Astroparticle Physics},
    author = {{Simons Observatory Collaboration}},
    month = feb,
    year = {2019},
    note = {arXiv:1808.07445 [astro-ph]},
    pages = {056},
}

@inproceedings{moncelsiReceiverDevelopmentBICEP2020,
    title = {Receiver development for {BICEP} {Array}, a next-generation {CMB} polarimeter at the {South} {Pole}},
    isbn = {978-1-5106-3693-4 978-1-5106-3694-1},
    doi = {10.1117/12.2561995},
    language = {en},
    urldate = {2026-04-07},
    booktitle = {Millimeter, {Submillimeter}, and {Far}-{Infrared} {Detectors} and {Instrumentation} for {Astronomy} {X}},
    publisher = {SPIE},
    author = {Moncelsi, Lorenzo and Ade, Peter A. and Ahmed, Zeeshan and Amiri, Mandana and Barkats, Denis and {Basu Thakur}, Ritoban and Bischoff, Colin A. and Bock, Jamie J. and Buza, Victor and Cheshire, James R. and Connors, Jake and Cornelison, James and Crumrine, Michael and Cukierman, Ari J. and Denison, Edward and Dierickx, Marion and Duband, Lionel and Eiben, Miranda and Fatigoni, Sofia and Filippini, Jeffrey P. and Goeckner-Wald, Neil and Goldfinger, David and Grayson, James A. and Grimes, Paul and Hall, Grantland and Halpern, Mark and Harrison, Samuel A. and Henderson, Shawn and Hildebrandt, Sergi and Hilton, Gene and Hubmayr, Johannes and Hui, Howard and Irwin, Kent D. and Kang, Jae Hwan and Karkare, Kirit S. and Kefeli, Sinan and Kovac, John M. and Kuo, Chao-Lin and Lau, Kenny and Leitch, Erik M. and Megerian, Krikor G. and Minutolo, Lorenzo and Nakato, Yuka and Namikawa, Toshiya and Nguyen, Hien T. and O'Brient, Roger C. and Palladino, Steven and Precup, Nathan and Prouve, Thomas and Pryke, Clement and Racine, Benjamin and Reintsema, Carl D. and Schillaci, Alessandro and Schmitt, Benjamin and Soliman, Ahmed and {St. Germaine}, Tyler and Steinbach, Bryan and Sudiwala, Rashmi and Thompson, Keith L. and Tucker, Carole and Turner, Anthony D. and Umiltà, Caterina and Vieregg, Abigail G. and Wandui, Albert and Weber, Alexis C. and Wiebe, Don V. and Willmert, Justin and Wu, Wai Ling K. and Yang, Hung-I E. and Yoon, Ki Won and Young, Edward Y. and Yu, Cyndia and Zeng, Lingzhen and Zhang, Cheng and Zhang, Silvia},
    editor = {Zmuidzinas, Jonas and Gao, Jian-Rong},
    month = dec,
    year = {2020},
    pages = {41},
}

@article{tristramPlanckConstraintsTensortoscalar2021,
    title = {Planck constraints on the tensor-to-scalar ratio},
    volume = {647},
    issn = {0004-6361, 1432-0746},
    url = {http://arxiv.org/abs/2010.01139},
    doi = {10.1051/0004-6361/202039585},
    urldate = {2026-05-05},
    journal = {Astronomy \& Astrophysics},
    author = {Tristram, M. and Banday, A. J. and Górski, K. M. and Keskitalo, R. and Lawrence, C. R. and Andersen, K. J. and Barreiro, R. B. and Borrill, J. and Eriksen, H. K. and Fernandez-Cobos, R. and Kisner, T. S. and Martínez-González, E. and Partridge, B. and Scott, D. and Svalheim, T. L. and Thommesen, H. and Wehus, I. K.},
    month = mar,
    year = {2021},
    note = {arXiv:2010.01139 [astro-ph]},
    pages = {A128},
}

@article{wolzSimonsObservatoryPipeline2024,
    title = {The {Simons} {Observatory}: pipeline comparison and validation for large-scale {B}-modes},
    volume = {686},
    issn = {0004-6361, 1432-0746},
    shorttitle = {The {Simons} {Observatory}},
    url = {http://arxiv.org/abs/2302.04276},
    doi = {10.1051/0004-6361/202346105},
    urldate = {2026-05-05},
    journal = {Astronomy \& Astrophysics},
    author = {Wolz, K. and Azzoni, S. and Hervias-Caimapo, C. and Errard, J. and Krachmalnicoff, N. and Alonso, D. and Baccigalupi, C. and Lizancos, A. Baleato and Brown, M. L. and Calabrese, E. and Chluba, J. and Dunkley, J. and Fabbian, G. and Galitzki, N. and Jost, B. and Morshed, M. and Nati, F.},
    month = jun,
    year = {2024},
    note = {arXiv:2302.04276 [astro-ph]},
    pages = {A16},
}

@article{campetiNewConstraintTensortoscalar2022a,
    title = {New constraint on the tensor-to-scalar ratio from the {Planck} and {BICEP}/{Keck} {Array} data using the profile likelihood},
    volume = {941},
    issn = {0004-637X, 1538-4357},
    url = {http://arxiv.org/abs/2205.05617},
    doi = {10.3847/1538-4357/ac9ea3},
    number = {2},
    urldate = {2025-12-10},
    journal = {The Astrophysical Journal},
    author = {Campeti, Paolo and Komatsu, Eiichiro},
    month = dec,
    year = {2022},
    note = {arXiv:2205.05617 [astro-ph]},
    pages = {110},
}

@article{heroldProfileLikelihoodsCosmology2025a,
    title = {Profile {Likelihoods} in {Cosmology}: {When}, {Why} and {How} illustrated with {$\Lambda$CDM}, {Massive} {Neutrinos} and {Dark} {Energy}},
    volume = {111},
    issn = {2470-0010, 2470-0029},
    shorttitle = {Profile {Likelihoods} in {Cosmology}},
    url = {http://arxiv.org/abs/2408.07700},
    doi = {10.1103/PhysRevD.111.083504},
    number = {8},
    urldate = {2025-12-14},
    journal = {Physical Review D},
    author = {Herold, Laura and Ferreira, Elisa G. M. and Heinrich, Lukas},
    month = apr,
    year = {2025},
    note = {arXiv:2408.07700 [astro-ph]},
    pages = {083504},
}

@article{cartinhourOnedimensionalMarginalDensity1990,
    title = {One-dimensional marginal density functions of a truncated multivariate normal density function},
    volume = {19},
    issn = {0361-0926},
    url = {https://doi.org/10.1080/03610929008830197},
    doi = {10.1080/03610929008830197},
    number = {1},
    urldate = {2026-07-20},
    journal = {Communications in Statistics - Theory and Methods},
    publisher = {Taylor \& Francis},
    author = {Cartinhour, Jack},
    month = jan,
    year = {1990},
    pages = {197--203},
}

@misc{zhouMassshiftingPhenomenonTruncated2020a,
    title = {Mass-shifting phenomenon of truncated multivariate normal priors},
    url = {http://arxiv.org/abs/2001.09391},
    doi = {10.48550/arXiv.2001.09391},
    urldate = {2026-07-20},
    publisher = {arXiv},
    author = {Zhou, Shuang and Ray, Pallavi and Pati, Debdeep and Bhattacharya, Anirban},
    month = may,
    year = {2020},
    note = {arXiv:2001.09391 [math.ST]},
}

@article{arrayBICEP2KeckArray2018,
    title = {{BICEP2} / {Keck} {Array} {X}: {Constraints} on {Primordial} {Gravitational} {Waves} using {Planck}, {WMAP}, and {New} {BICEP2}/{Keck} {Observations} through the 2015 {Season}},
    volume = {121},
    issn = {0031-9007, 1079-7114},
    shorttitle = {{BICEP2} / {Keck} {Array} {X}},
    url = {http://arxiv.org/abs/1810.05216},
    doi = {10.1103/PhysRevLett.121.221301},
    number = {22},
    urldate = {2026-07-31},
    journal = {Physical Review Letters},
    author = {{BICEP/Keck Collaboration}},
    month = nov,
    year = {2018},
    note = {arXiv:1810.05216 [astro-ph.CO]},
    pages = {221301},
}

@misc{reiersrudLikelihoodBasedConfidenceCurves2026,
  title = {Likelihood-{Based} {Confidence} {Curves} for {Bounded} {Parameters}},
  url = {http://arxiv.org/abs/2610.28235},
  doi = {10.48550/arXiv.2610.28235},
  urldate = {2026-10-22},
  publisher = {arXiv},
  author = {Reiersrud, Hedvig Borgen and {Bertinelli Salucci}, Clara and {De Bin}, Riccardo and Brazzale, Alessandra Rosalba},
  month = oct,
  year = {2026},
  note = {arXiv:2610.28235 [stat.ME]},
}

@article{prekopaLogarithmicConcave1973,
    author = {Pr{\'e}kopa, Andr{\'a}s},
    title = {On logarithmic concave measures and functions},
    journal = {Acta Scientiarum Mathematicarum},
    volume = {34},
    pages = {335--343},
    year = {1973},
    url = {https://acta.bibl.u-szeged.hu/14411/},
}

@article{vagnozziNeutrinoMassDarkEnergy2018,
    author = {Vagnozzi, Sunny and Dhawan, Suhail and Gerbino, Martina and Freese, Katherine and Goobar, Ariel and Mena, Olga},
    title = {Constraints on the sum of the neutrino masses in dynamical dark energy models with {$w(z)\geq-1$} are tighter than those obtained in {$\Lambda$CDM}},
    journal = {Physical Review D},
    volume = {98},
    pages = {083501},
    year = {2018},
    doi = {10.1103/PhysRevD.98.083501},
    url = {https://arxiv.org/abs/1801.08553},
}

@article{Lewis:1999bs,
    author         = "Lewis, Antony and Challinor, Anthony and Lasenby, Anthony",
    title          = "{Efficient computation of CMB anisotropies in closed FRW models}",
    journal        = "The Astrophysical Journal",
    volume         = "538",
    year           = "2000",
    pages          = "473--476",
    doi            = "10.1086/309179",
    eprint         = "astro-ph/9911177",
    archivePrefix  = "arXiv",
    primaryClass   = "astro-ph",
    SLACcitation   = "%%CITATION = ASTRO-PH/9911177;%%"
}

@misc{salucciAsymptoticDistributionLikelihood2026,
  title         = {Asymptotic Distribution of the Likelihood Ratio Test Statistic with Inequality-Constrained Nuisance Parameters},
  author        = {{Bertinelli Salucci}, Clara},
  year          = {2026},
  publisher     = {arXiv},
  month         = jan,
  note          = {arXiv:2601.03909 [stat.ME]},
  doi           = {10.48550/arXiv.2601.03909},
  url           = {http://arxiv.org/abs/2601.03909}
}

\appendix
\section{Fraction of marginal curves peaking at zero}
\label{app:marginal-atom}

Section~\ref{subsec:atom} derives this fraction with one bounded
nuisance. For BK15 with decorrelation free
(Sec.~\ref{subsec:decorrelation}) two nuisances are bounded, so here we
repeat the argument in a form that allows for this. We also show the
concavity used in Sec.~\ref{subsec:atom}.

\begin{figure*}
\renewcommand{\thefigure}{B1}
\centering
\includegraphics[width=\textwidth]{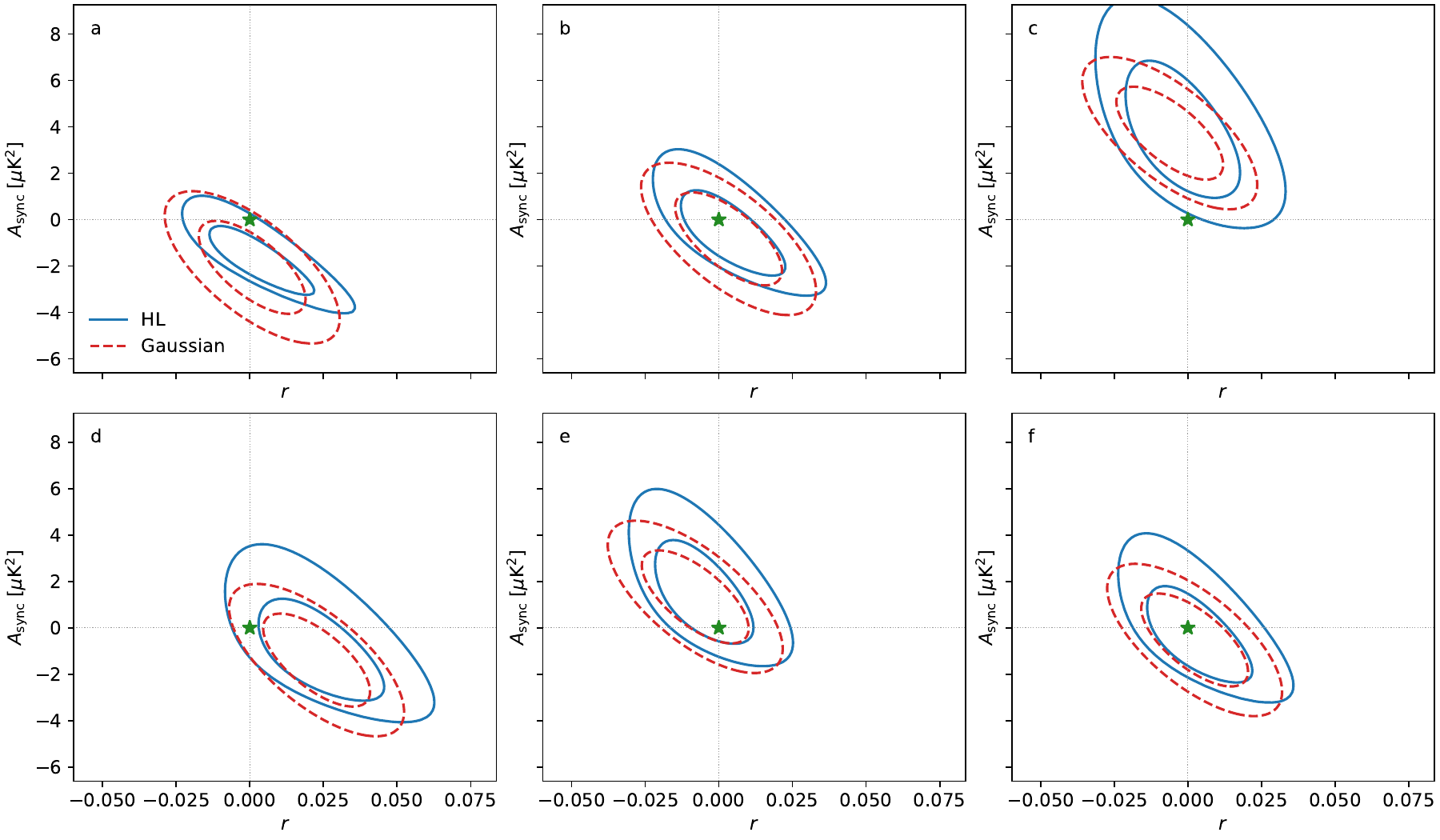}
\caption{Likelihood in $(r,A_{\rm sync})$ after integrating over
$A_{\rm dust}$, for six null realisations, from HL (blue) and the
fixed-covariance Gaussian likelihood (red dashed) applied to the same
bandpowers with the same prior on $A_{\rm dust}$. Contours are at
$\Delta\chi^2=2.30$ and $6.17$ relative to each surface's maximum on the
plotted grid. The axes extend to negative amplitudes to show the shape
across the boundaries. Stars mark the null.}
\label{fig:null_sims_app}
\end{figure*}
\addtocounter{figure}{-1}

\subsection{General result}
\label{app:atom_derivation}

Let $x\ge0$ be the parameter of interest and $\boldsymbol{y}$ the
$p$ bounded nuisances (where $y_a\geq0$). As in Sec.~\ref{sec:toy}, all parameters are zero in the
null model, have flat priors, and are rescaled to unit variance.
Integrating out the interior nuisances with flat, unbounded priors
leaves a Gaussian likelihood with covariance
$[\mathcal I^{-1}]_{\psi\psi}$ (Sec.~\ref{sec:saluccirho}), which we
write as
\begin{equation}
\Sigma=\begin{pmatrix}
1&\boldsymbol\rho^{\rm T}\\
\boldsymbol\rho&\Sigma_y
\end{pmatrix},
\label{eq:setup}
\end{equation}
where $\rho_a$ is the correlation between $x$ and $y_a$, and
$\Sigma_y$ is the correlation matrix of the nuisances. Under the
null, the unconstrained best fits $(\hat x,\hat{\boldsymbol y})$ are
distributed as $\mathcal N(\boldsymbol 0,\Sigma)$
(Eq.~\ref{eq:fisher_scatter}).

The likelihood is Gaussian in $(x,\boldsymbol y)$, and so
log-concave. Restricting it to the convex region $\boldsymbol y\ge0$
keeps this property, and so does integrating over $\boldsymbol y$
\citep{prekopaLogarithmicConcave1973}. Hence
$\ell_{\rm marg}=\ln L_{\rm marg}$ is concave, and its maximum over
$x\ge0$ is at zero exactly when its slope at zero is nonpositive.

To find this slope, we write the likelihood as
$\exp[-(x-\hat x)^2/2]$ times a Gaussian in $\boldsymbol y$. This is
the usual conditional of a Gaussian with mean
$\boldsymbol\mu+\boldsymbol\rho x$ and covariance $S$, where
\begin{equation*}
\boldsymbol\mu=\hat{\boldsymbol y}-\boldsymbol\rho\hat x,
\qquad
S=\Sigma_y-\boldsymbol\rho\boldsymbol\rho^{\rm T}.
\end{equation*}
Integrating over $y_a\ge0$ gives
\begin{equation}
\begin{aligned}
L_{\rm marg}(x)&\propto\exp\left[-\tfrac12(x-\hat x)^2\right]Q(x),\\
Q(x)&=\int_{y_a\ge0}
\mathcal N(\boldsymbol y;\boldsymbol\mu+\boldsymbol\rho x,S)\,
\mathrm d^p\boldsymbol y,
\end{aligned}
\label{eq:general_marg}
\end{equation}
where $Q(x)$ is the probability that the Gaussian in $\boldsymbol y$
lies in the allowed region at that $x$. For one nuisance this is
Eq.~\eqref{eq:marg_analytic}, with $Q(x)=\Phi(w+\kappa x)$.
Differentiating the logarithm gives
\begin{equation*}
\ell'_{\rm marg}(x)=\hat x-x+\frac{Q'(x)}{Q(x)}
=\hat x-x+\boldsymbol\rho^{\rm T}S^{-1}
\langle\boldsymbol y-\boldsymbol\mu-\boldsymbol\rho x\rangle,
\end{equation*}
where $\langle\cdot\rangle$ is the average over the Gaussian in
$\boldsymbol y$ restricted to $y_a\ge0$. At $x=0$,
\begin{equation}
\ell'_{\rm marg}(0)
=\hat x+\boldsymbol\rho^{\rm T}S^{-1}\boldsymbol\delta(\boldsymbol\mu)
\label{eq:general_score_zero}
\end{equation}
where $\boldsymbol\delta(\boldsymbol\mu)=\langle\boldsymbol y\rangle-\boldsymbol\mu$
is the shift in the mean of the Gaussian in $\boldsymbol y$ when it is
restricted to $y_a\ge0$. The bounds push the nuisances up by $\boldsymbol\delta$, and through
the correlations this tilts the marginal curve in $x$. With one
nuisance, a negative correlation tilts it towards $x=0$.

Under the null, $\hat x$ and $\boldsymbol\mu$ are uncorrelated, since
\begin{equation*}
\operatorname{Cov}(\hat x,\boldsymbol\mu)
=\operatorname{Cov}(\hat x,\hat{\boldsymbol y})
-\boldsymbol\rho\operatorname{Var}(\hat x)
=\boldsymbol\rho-\boldsymbol\rho=\boldsymbol 0 .
\end{equation*}
So $\hat x\sim\mathcal N(0,1)$ is independent of
$\boldsymbol\mu\sim\mathcal N(\boldsymbol 0,S)$. At fixed
$\boldsymbol\mu$, the probability that the slope is nonpositive is
$\Phi[-\boldsymbol\rho^{\rm T}S^{-1}\boldsymbol\delta(\boldsymbol\mu)]$.
Averaging over $\boldsymbol\mu$ gives
\begin{equation}
P_0^{\rm marg}
=\int\mathcal N(\boldsymbol\mu;\boldsymbol 0,S)\,
\Phi\!\left[-\boldsymbol\rho^{\rm T}S^{-1}\boldsymbol\delta(\boldsymbol\mu)\right]
\mathrm d^p\boldsymbol\mu .
\label{eq:three_boundary_reference}
\end{equation}
For $p=1$, $S=1-\rho^2$, and $\delta$ is the familiar shift of a
truncated normal,
\begin{equation*}
\delta=\sqrt{1-\rho^2}\,m(w),\qquad w=\frac{\mu}{\sqrt{1-\rho^2}},
\end{equation*}
with $m$ as in Sec.~\ref{subsec:atom}. Then
$\rho S^{-1}\delta=\kappa m(w)$, and
Eqs.~\eqref{eq:general_score_zero} and~\eqref{eq:three_boundary_reference}
become Eqs.~\eqref{eq:score_zero} and~\eqref{eq:marg_atom}.

\subsection{Two bounded nuisances}
\label{app:three_boundary_reference}

For BK15 with decorrelation free, $x$ is the rescaled $r$ and
$\boldsymbol y$ contains the rescaled $(A_{\rm sync},u)$. The
correlations with $r$ are in Table~\ref{tab:bk_correlations}, and the
correlation between $A_{\rm sync}$ and $u$ is $0.033$. The released
prior $0.2\le\Delta_{\rm d}\le1$ gives $u\le0.8$, more than 20 standard
deviations from zero, so we integrate over $u\ge0$ without an upper
limit.

For two nuisances, the slope term
$\boldsymbol\rho^{\rm T}S^{-1}\boldsymbol\delta=Q'(0)/Q(0)$
(Eq.~\ref{eq:general_score_zero}) can be written in terms of univariate
and bivariate normal distribution functions. Evaluating
Eq.~\eqref{eq:three_boundary_reference} numerically with these
correlations gives $P_0^{\rm marg}\simeq0.701$.

\subsection{Grid check of the point mass}
\label{app:grid_convergence}

Table~\ref{tab:atom_convergence} compares Eq.~\eqref{eq:marg_atom} with
the grid of Sec.~\ref{sec:gridmethod}. In our simple implementation with $N=10^4$ the two agree to
better than $10^{-3}$ at every $\rho$. The remaining difference is
expected as realisations whose marginal maximum lies within one grid
spacing $h$ of $x=0$ are counted as peaking at zero, so the grid slightly
overestimates $P_0$, by an amount proportional to $h$.

\begin{table}
\centering
\caption{Marginal point mass from numerical quadrature of
Eq.~\eqref{eq:marg_atom} and from the grid with $N=10^4$
($h=1.6\times10^{-3}$).}
\label{tab:atom_convergence}
\begin{tabular}{rccc}
\hline
$\rho$ & Quadrature $P_0$ & Grid $P_0$ & Grid $-$ quadrature\\
\hline
$-0.8$ & 0.82500 & 0.82513 & $+0.00013$\\
$-0.3$ & 0.60950 & 0.60976 & $+0.00026$\\
$0.0$  & 0.50000 & 0.50064 & $+0.00064$\\
$0.3$  & 0.39050 & 0.39087 & $+0.00038$\\
$0.8$  & 0.17500 & 0.17551 & $+0.00051$\\
\hline
\end{tabular}
\end{table}

\section{The bandpower model}
\label{app:bandpower_details}
\setcounter{figure}{1}

Table~\ref{tab:sim_params} lists the parameters of the bandpower model
of Sec.~\ref{subsec:sims}. We use the released bandpasses for BICEP3 at
95\,GHz, BICEP2/Keck at 150\,GHz and Keck at 220\,GHz, and the released
BK18 noise spectra (Figure 3 of \citealt{collaborationBICEPKeckXIII2021a}).

For $\nu_b$ Gaussian modes, the covariance of the measured spectra in the model is
\begin{equation}
\operatorname{Cov}(\hat C_b^{ij},\hat C_b^{kl})
=\frac{C_b^{ik}C_b^{jl}+C_b^{il}C_b^{jk}}{\nu_b},
\end{equation}
where $i,j,k,l$ label frequencies and $C_b^{ij}$ are the elements of
$\mathbf C_b(\theta_0)$, including noise. This gives $\mathbf M_b$ in
Eq.~\eqref{eq:bandpower_gaussian}, with no correlation between bins. The intra-bin covariance is qualitatively similar to that of the BK18 bandpower covariance
\citep{collaborationBICEPKeckXIII2021a}.

\begin{table}
\centering
\caption{Configuration of the bandpower simulations. Foreground amplitudes
are defined at $\ell=80$, with dust at 353\,GHz and synchrotron at 23\,GHz.
Noise powers vary across bins. The values shown are for the nominal
centre $\ell_b=72.5$.}
\label{tab:sim_params}
\setlength{\tabcolsep}{4pt}
\begin{tabular}{lc}
\hline
Quantity & Value\\
\hline
Frequencies & $\{95,150,220\}\,\mathrm{GHz}$\\
Multipole bins & $20$--$54$, $55$--$89$, \ldots, $300$--$334$\\
Sky fraction & $f_{\rm sky}=0.01$\\
Effective modes $\nu_b$ & $26,51,75,100,124,149,173,198,222$\\
CMB spectra & CAMB tensor and lensing\\
Tensor spectral index $n_t$ & $0$\\
Dust index $\beta_{\rm dust}$ & $1.6$\\
Dust temperature $T_d$ & $19.6\,\mathrm K$\\
Synchrotron index $\beta_{\rm s}$ & $-3.1$\\
Dust slope $\alpha_{\rm dust}$ & $-0.4$\\
Synchrotron slope $\alpha_{\rm s}$ & $-0.6$\\
Noise at 95\,GHz & $0.00182\,\mu{\rm K}^2$\\
Noise at 150\,GHz & $0.00219\,\mu{\rm K}^2$\\
Noise at 220\,GHz & $0.0213\,\mu{\rm K}^2$\\
Null $A_{\rm dust}$ & $3.75\,\mu{\rm K}^2$\\
\hline
\end{tabular}
\end{table}

Figure~\ref{fig:null_sims_app} shows that the two likelihoods give a similar
anticorrelated orientation across realisations. The HL contours are
larger where the fitted power happens to be larger (panels c and d), because the
bandpower variance follows the model power, while the fixed-covariance
Gaussian contours keep the same size and shape. This changes the null
distribution only at the per cent level
(Sec.~\ref{subsec:profile_marginal_sims}).

\begin{figure}
\centering
\includegraphics[width=\linewidth]{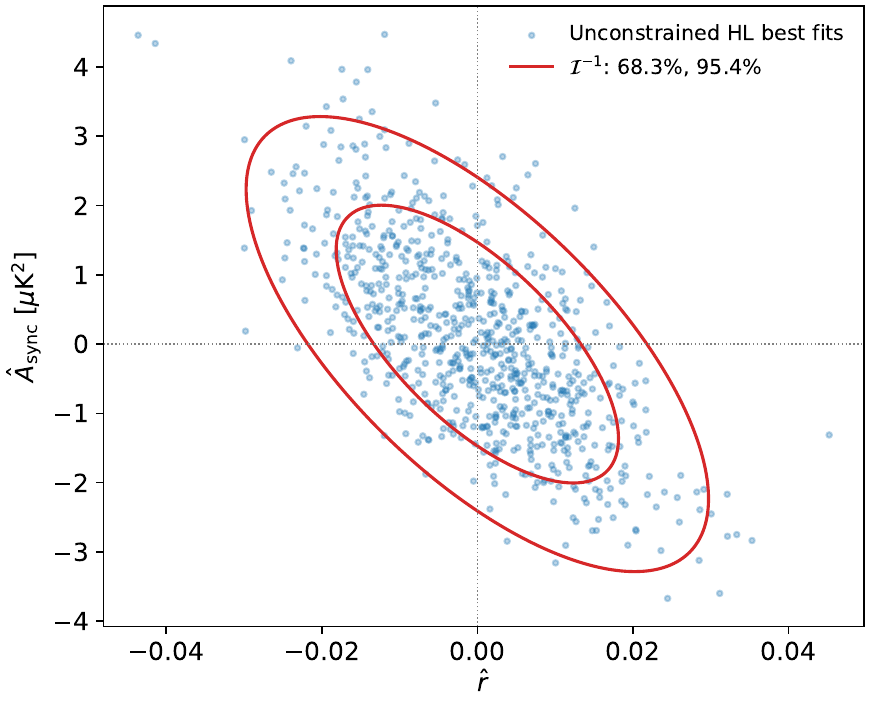}
\caption{Unconstrained HL best fits $(\hat r,\hat A_{\rm sync})$ from
800 null realisations. Red contours enclose 68.3 and 95.4 per cent of
the Gaussian distribution whose covariance is the $(r,A_{\rm sync})$
block of $\mathcal I^{-1}$, with $\rho_{\rm eff}=-0.680$.}
\label{fig:mle}
\end{figure}

Figure~\ref{fig:mle} shows that the maximum likelihood estimates across realisations scatter according to the covariance of the null model. We maximise the HL likelihood over all three
amplitudes in each of 800 null realisations, allowing negative $r$ and
$A_{\rm sync}$ wherever $\mathbf C_b(\theta)$ remains positive definite.

\end{document}